\pdfoutput=1

\documentclass[10pt,a4paper,twocolumn]{article}
\usepackage[a4paper,left=14mm,right=14mm,top=23.5mm,bottom=23.5mm,footskip=11mm]{geometry}
\usepackage{graphicx}
\usepackage{amsmath,amssymb,amsthm}
\usepackage[authoryear,round]{natbib}
\usepackage{enumitem}
\usepackage{titlesec}
\usepackage{caption}
\usepackage{microtype}
\usepackage[hidelinks,hypertexnames=false]{hyperref}
\hypersetup{
  pdftitle={Time-Consistent Moment Certificates for Chance-Constrained Stopping},
  pdfauthor={Doyoung Heo, SooJean Han},
  pdfkeywords={Markov decision process, Stochastic control, Synthesis of stochastic systems}
}
\AtBeginDocument{%
  \setlength{\abovedisplayskip}{4pt plus 1pt minus 2pt}%
  \setlength{\belowdisplayskip}{4pt plus 1pt minus 2pt}%
  \setlength{\abovedisplayshortskip}{1pt plus 1pt}%
  \setlength{\belowdisplayshortskip}{3pt plus 1pt minus 1pt}%
}
\setlist[itemize]{label=$\bullet$,leftmargin=1.9em,topsep=1pt plus 2pt,itemsep=1pt plus 1.5pt,parsep=0pt}
\titleformat{\section}{\centering\normalfont\normalsize}{\thesection.}{0.55em}{\MakeUppercase}
\titleformat{\subsection}{\normalfont\normalsize\itshape}{\thesubsection}{0.55em}{}
\titlespacing*{\section}{0pt}{10pt plus 2pt minus 2pt}{6pt plus 1pt}
\titlespacing*{\subsection}{0pt}{8pt plus 2pt minus 1pt}{5pt plus 1pt}
\newcommand{\eqn}[1]{\eqref{eq:#1}}

\theoremstyle{plain}
\newtheorem{theorem}{Theorem}[section]

\newtheorem{proposition}[theorem]{Proposition}

\theoremstyle{definition}

\newtheorem{assump}{Assumption}[section]

\theoremstyle{remark}
\newtheorem{remark}{Remark}[section]

\title{Time-Consistent Moment Certificates for Chance-Constrained Stopping}
\author{Doyoung Heo \and SooJean Han}
\date{}

\renewenvironment{abstract}{\noindent\textbf{Abstract:} }{\par}
\begin{document}
\twocolumn[{%
\begin{center}
\vspace*{15pt}
\begin{minipage}{0.8\textwidth}
\centering
{\Large\bfseries Time-Consistent Moment Certificates for\\Chance-Constrained Stopping\par}
\vspace{11pt}
{\normalsize\bfseries Doyoung Heo\textsuperscript{*}\qquad
SooJean Han\textsuperscript{**}\par}
\vspace{8pt}
{\small\itshape
\textsuperscript{*}KAIST, Daejeon, Republic of Korea (e-mail: dyheo619@kaist.ac.kr)\\
\textsuperscript{**}KAIST, Daejeon, Republic of Korea (e-mail: soojean@kaist.ac.kr)\par}
\vspace{10pt}
\hrule
\vspace{11pt}
\begin{minipage}{\linewidth}
\begin{abstract}
We study finite Markov decision processes with binary \emph{continue/stop} actions under a probabilistic budget constraint on the cumulative cost before stopping.
To avoid intractable distributional analysis, we develop a tractable, distribution-free certification framework based on exact computation of the first two moments of the hitting cost via linear systems on non-target states.
Using Cantelli's inequality, we obtain a simple sufficient condition that certifies the chance constraint using only the mean and standard deviation, and which can be re-evaluated online with the remaining budget.
We also establish structural properties ensuring well-posedness and monotone stopping geometry.
Experiments on an energy-constrained stochastic navigation benchmark demonstrate a stability--performance tradeoff: compared to sampling-based VaR/CVaR baselines, the proposed method achieves competitive safe utility while significantly reducing cost variability.
\end{abstract}
\par\vspace{10pt}
\end{minipage}
\vspace{5pt}
\hrule
\end{minipage}
\end{center}
\vspace{8pt}
}]

\section{Introduction}

\subsection{Motivation and Problem Overview}

In many sequential decision problems, costs accumulate until a stopping time, and controlling only the expected cost is insufficient under resource constraints.
Safety is more naturally expressed as a probabilistic budget constraint,
\begin{equation}
\mathbb{P}(C \le B) \ge \alpha,
\end{equation}
where $C$ denotes the cumulative cost before stopping.

Designing stopping policies under such chance constraints is challenging because the distribution of $C$ depends on the entire system trajectory and is generally intractable.
We develop a tractable, distribution-free framework for finite MDPs with binary \emph{continue/stop} actions, showing that probabilistic safety can be certified using only the mean and variance of the hitting cost, without sampling or explicit distribution modeling. Risk-sensitive formulations based on CVaR have been widely studied in MDPs
\cite{rockafellar2000optimization},
\cite{NIPS2015_64223ccf}.

\subsection{Contributions}

The main contributions are:

\begin{itemize}

\item \textbf{Exact moment characterization.}
We derive linear systems for the mean and second moment of the cumulative hitting cost, without state augmentation or discretization.
\vspace{0.5em}
\item \textbf{Distribution-free certification.}
These moments yield a tractable analytic condition that guarantees the probabilistic budget constraint without sampling or distributional assumptions.

\end{itemize}
\section{Problem Formulation}

\subsection{Continue/Stop MDP with Chance Constraint}

We consider a finite Markov decision process (MDP) \cite{puterman1990markov} $(\mathcal{X}\cup\{x_{\mathrm{TAR}}\},\mathcal{A},P,r,c,\gamma)$, where
$\mathcal{X}$ is the set of decision states and $x_{\mathrm{TAR}}\notin\mathcal{X}$ is absorbing.
Here
$\mathcal{A}=\{a_c,a_s\}$ consists of \emph{continue} and \emph{stop} actions,
$P(\cdot\mid x,a)$ is the transition kernel,
$r(x,a,x')$ and $c(x,a,x')$ are transition-dependent reward and cost,
and $\gamma\in(0,1]$ is the discount factor.

The process starts in $\mathcal{X}$. For $x\in\mathcal{X}$,
$P(\mathcal{X}\mid x,a_c)=1$ and $P(x_{\mathrm{TAR}}\mid x,a_s)=1$.
The stop action yields terminal reward $r(x,a_s,x_{\mathrm{TAR}})=R(x)$ and zero cost.

A Markov policy is a mapping $\pi:\mathcal{X}\to\mathcal{A}$.
Under $\pi$, define the stopping time
\begin{equation}
T := \inf\{t\ge 0:\pi(x_t)=a_s\},
\end{equation}
and the cumulative cost incurred before stopping
\begin{equation}\label{eq:general_cost}
C := \sum_{t=0}^{T-1} c(x_t,a_c,x_{t+1}).
\end{equation}
Given a budget $B>0$ and confidence level $\alpha\in(0,1)$,
we require that the budget is respected with high probability, i.e.,
$\mathbb{P}_\pi(C\le B)\ge \alpha$.

The expected utility is
\begin{equation}
J(\pi)
:=
\mathbb{E}_\pi\!\left[
\sum_{t=0}^{T-1}\gamma^t r(x_t,a_c,x_{t+1})
+\gamma^T R(x_T)
\right].
\end{equation}
and the general chance-constrained stopping problem is
\vspace{0.25em}
\begin{equation}\label{eq:general_ccosp}
\boxed{
\begin{aligned}
\max_{\pi}\quad & J(\pi)\\
\text{s.t.}\quad & \mathbb{P}_\pi(C\le B)\ge \alpha.
\end{aligned}}
\tag{P}
\end{equation}

Chance-constrained and constrained MDP formulations have been studied in various contexts
\cite{altman2021constrained}.

\subsection{Target-Set Stopping Reduction}

To obtain a structured formulation, we restrict attention to
\emph{target-set stopping policies}.
Let $\mathcal{T}\subseteq\mathcal{X}$
be a designated target set and define the first hitting time
\begin{equation}
\tau_{\mathcal{T}}
:=
\inf\{t \ge 0 : x_t \in \mathcal{T}\}.
\end{equation}

The associated target-set policy $\pi^{\mathcal{T}}$ is defined by
\begin{equation}
\pi^{\mathcal{T}}(x)
=
\begin{cases}
a_c, & x \notin \mathcal{T},\\
a_s, & x \in \mathcal{T}.
\end{cases}
\end{equation}
Under this policy, the stopping time satisfies $T=\tau_{\mathcal{T}}$,
and the cumulative cost~\eqn{general_cost} reduces to
\begin{equation}
C_{\mathcal{T}}
=
\sum_{t=0}^{\tau_{\mathcal{T}}-1}
c(x_t,a_c,x_{t+1}).
\end{equation}

\begin{assump}[Almost-sure termination]
\label{ass:almost-sure-termination}
For each candidate $\mathcal{T}$, $\tau_{\mathcal{T}}$ is almost surely finite under
$\pi^{\mathcal{T}}$ from every $x\in\mathcal{X}$.
\end{assump}

The chance-constrained problem~\eqn{general_ccosp} can therefore be written as
\begin{equation}
\boxed{
\begin{aligned}
\max_{\mathcal{T}\subseteq\mathcal{X}}
\quad & J(\pi^{\mathcal{T}})\\
\text{s.t.}\quad
& \mathbb{P}\!\left(C_{\mathcal{T}}\le B\right)\ge \alpha.
\end{aligned}}
\tag{$\text{P}_\mathcal{T}$}
\end{equation}
\vspace{0.25em}
\begin{remark}
Because the action space is binary $\{a_c,a_s\}$,
any deterministic Markov stopping policy
is uniquely determined by its stop region
$\mathcal{T}_\pi := \{x\in\mathcal{X}:\pi(x)=a_s\}$.
Hence optimizing over target sets is equivalent to
optimizing over deterministic Markov stopping policies.
\end{remark}

\vspace{0.5em}
\begin{assump}[Finite second moment]
For every target set $\mathcal{T}$ considered and every initial state,
$\mathbb{E}[C_{\mathcal{T}}^2] < \infty$.
\end{assump}

\section{Moment-Based Certified Stopping}
\label{sec:moment-based-stopping}

\subsection{First-Hitting Moment Computation}

Let $\mathcal{X}_{\mathcal{T}} := \mathcal{X}\setminus \mathcal{T}$ denote the non-target decision states.
The hitting cost is zero on $\mathcal{T}$.
Define the continue kernel $P_c(y\mid x):=P(y\mid x,a_c)$.

Define the \emph{restricted continue transition matrix}
$P_{\mathcal{T}}\in\mathbb{R}^{|\mathcal{X}_{\mathcal{T}}|\times|\mathcal{X}_{\mathcal{T}}|}$ by
\begin{equation}
[P_{\mathcal{T}}]_{xy} := P_c(y\mid x),
\qquad x,y\in\mathcal{X}_{\mathcal{T}}.
\end{equation}
Define the expected one-step cost vector $\bar c\in\mathbb{R}^{|\mathcal{X}_{\mathcal{T}}|}$ by
\begin{equation}
\bar c(x) := \sum_{y\in\mathcal{X}} P_c(y\mid x)\,c(x,a_c,y),
\qquad x\in\mathcal{X}_{\mathcal{T}}.
\end{equation}

\begin{proposition}[First moment]
Let $\mu(x;\mathcal{T}) := \mathbb{E}[C_{\mathcal{T}}\mid x_0=x]$ for $x\in\mathcal{X}_{\mathcal{T}}$,
and collect these values into the vector
$\mu \in \mathbb{R}^{|\mathcal{X}_{\mathcal{T}}|}$ indexed by $x\in\mathcal{X}_{\mathcal{T}}$.
Then $\mu$ satisfies the linear system
\begin{equation}
(I-P_{\mathcal{T}})\mu = \bar c.
\end{equation}
\end{proposition}
\vspace{0.25em}
\begin{proposition}[Second moment]
Let $m_2(x;\mathcal{T}) := \mathbb{E}[C_{\mathcal{T}}^2\mid x_0=x]$ for $x\in\mathcal{X}_{\mathcal{T}}$,
and collect these values into the vector
$m_2 \in \mathbb{R}^{|\mathcal{X}_{\mathcal{T}}|}$ indexed by $x\in\mathcal{X}_{\mathcal{T}}$.
Define the vector $b(\mu)\in\mathbb{R}^{|\mathcal{X}_{\mathcal{T}}|}$ componentwise by
\begin{equation}
[b(\mu)]_x := b_x(\mu),
\qquad x\in\mathcal{X}_{\mathcal{T}},
\end{equation}
where each scalar component $b_x(\mu)$ is given by
\begin{equation}
b_x(\mu)
:=
\sum_{y\in\mathcal{X}}
P_c(y\mid x)\Big(c(x,a_c,y)^2 + 2\,c(x,a_c,y)\,\mu(y;\mathcal{T})\Big).
\end{equation}
Then $m_2$ satisfies the linear system
\begin{equation}
(I-P_{\mathcal{T}})m_2 = b(\mu),
\end{equation}
and the variance is given by
\begin{equation}
\sigma^2(x;\mathcal{T}) = m_2(x;\mathcal{T}) - \mu(x;\mathcal{T})^2.
\end{equation}
\end{proposition}
\noindent
Intuitively, $\mu(x;\mathcal{T})$ represents the expected cumulative cost required to reach the target set when starting from state $x$, while $\sigma(x;\mathcal{T})$ quantifies the variability of that cost due to stochastic transitions. Together, they summarize the average effort and its uncertainty before stopping.

\subsection{Cantelli-Based Certificate}

The following inequality, known as Cantelli's inequality (or the one-sided Chebyshev inequality), is classical \cite{glivenko1933sulla}.
\vspace{0.5em}
\begin{theorem}[Cantelli inequality]
Let $Z$ be a real-valued random variable with mean $\mu$
and variance $\sigma^2$. For any $B > \mu$,
\begin{equation}
\mathbb{P}(Z \le B)
\ge
1 - \frac{\sigma^2}{\sigma^2 + (B-\mu)^2}.
\end{equation}
\end{theorem}

For a prescribed confidence level $\alpha\in(0,1)$,
define
\begin{equation}
\kappa_\alpha := \sqrt{\frac{\alpha}{1-\alpha}}.
\end{equation}
A sufficient condition for $\mathbb{P}(Z \le B)\ge \alpha$
is therefore
\begin{equation}
\mu + \kappa_\alpha \sigma \le B.
\end{equation}

\begin{proposition}[Certified feasibility]
Let $\mu(x_0;\mathcal{T})$ and $\sigma(x_0;\mathcal{T})$
denote the mean and standard deviation of
$C_{\mathcal{T}}$ under $\pi^{\mathcal{T}}$.
If
\begin{equation}
\mu(x_0;\mathcal{T})
+
\kappa_\alpha
\sigma(x_0;\mathcal{T})
\le B,
\end{equation}
then
\begin{equation}
\mathbb{P}_{x_0}^{\pi^{\mathcal{T}}}
\!\left(C_{\mathcal{T}} \le B\right)
\ge \alpha.
\end{equation}
\end{proposition}

\noindent
Intuitively, the condition $\mu + \kappa_\alpha \sigma \le B$ ensures that the expected cost together with a risk-dependent safety margin remains within the available budget.

\subsection{Online Re-Certification}

The Cantelli-based certificate admits a recursive implementation.
Let
\begin{equation}
C_{0:t}
=
\sum_{\tau=0}^{t-1}
c(x_\tau,a_c,x_{\tau+1})
\end{equation}
denote the realized cumulative cost up to time $t$,
and define the remaining budget
\begin{equation}
\beta_t := B - C_{0:t}.
\end{equation}

\begin{proposition}[Time-consistent certification]
For any time $t$ and state $x_t$,
if
\begin{equation}
\mu(x_t;\mathcal{T})
+
\kappa_\alpha \sigma(x_t;\mathcal{T})
\le
\beta_t,
\end{equation}
then
\begin{equation}
\mathbb{P}_{x_t}^{\pi^{\mathcal{T}}}
\!\left(
C_{\mathcal{T}} \le \beta_t
\right)
\ge
\alpha.
\end{equation}
\end{proposition}

\noindent
Intuitively, the same safety condition can be re-evaluated at every state using the remaining budget, allowing the policy to verify feasibility throughout execution.

\vspace{0.5em}
\noindent
\textbf{Implementation Procedure.}
\begin{itemize}
\item \emph{Offline:} For each candidate target set $\mathcal{T}$,
compute $\mu(\cdot;\mathcal{T})$ and $\sigma(\cdot;\mathcal{T})$.
Select a target set satisfying
$\mu(x_0;\mathcal{T}) + \kappa_\alpha \sigma(x_0;\mathcal{T}) \le B$.
\vspace{0.5em}
\item \emph{Online:} At state $x_t$ with remaining budget $\beta_t$,
continue only if
$\mu(x_t;\mathcal{T}) + \kappa_\alpha \sigma(x_t;\mathcal{T}) \le \beta_t$;
otherwise, stop.
\end{itemize}

\section{Structural Properties}

\subsection{Well-Posedness via Contraction}

Fix a target set $\mathcal{T}$ and recall the restricted continue matrix
$P_{\mathcal{T}} \in \mathbb{R}^{|\mathcal{X}_{\mathcal{T}}|\times|\mathcal{X}_{\mathcal{T}}|}$.
For each $x\in\mathcal{X}_{\mathcal{T}}$, the row sum
$\sum_{y\in\mathcal{X}_{\mathcal{T}}}[P_{\mathcal{T}}^n]_{xy}
=\mathbb{P}_x^{\pi^{\mathcal{T}}}(\tau_{\mathcal{T}}>n)$
tends to zero by Assumption~\ref{ass:almost-sure-termination}.
Thus $P_{\mathcal{T}}^n\to 0$, so
\[
\rho(P_{\mathcal{T}}) < 1,
\]
which implies that $(I-P_{\mathcal{T}})$ is invertible.

\vspace{0.5em}

\begin{theorem}[Contraction and uniqueness of moment equations]
Define the affine operators
\begin{equation}
\mathcal{F}_1(v) := \bar c + P_{\mathcal{T}} v,
\qquad
\mathcal{F}_2(w) := b(\mu) + P_{\mathcal{T}} w,
\end{equation}
where $\mu$ solves $(I-P_{\mathcal{T}})\mu=\bar c$ and
$b(\mu)$ is defined in Section~\ref{sec:moment-based-stopping}.

If $\rho(P_{\mathcal{T}})<1$, then both $\mathcal{F}_1$ and $\mathcal{F}_2$
are contractions under a suitable vector norm.
Consequently, the linear systems
\begin{equation}
(I-P_{\mathcal{T}})\mu=\bar c,
\qquad
(I-P_{\mathcal{T}})m_2=b(\mu)
\end{equation}
admit unique solutions.
\end{theorem}

\begin{proof}[Proof sketch]
Since $\rho(P_{\mathcal{T}})<1$, there exists an induced matrix norm
such that $\|P_{\mathcal{T}}\|<1$. Hence
\[
\|\mathcal{F}_i(x)-\mathcal{F}_i(y)\|
=
\|P_{\mathcal{T}}(x-y)\|
\le
\|P_{\mathcal{T}}\|\,\|x-y\|,
\quad i=1,2,
\]
so both operators are contractions.
Banach's fixed-point theorem yields existence and uniqueness of the solutions.
\end{proof}
\begin{remark}[Interpretation]
The condition $\rho(P_{\mathcal{T}})<1$ reflects transience of the
continue dynamics, implying almost-sure exit from the non-target region.
Consequently, the first two hitting-cost moments are finite and uniquely determined.
\end{remark}

\subsection{Monotone Structure of Stop Regions}

We now characterize when the optimal stop region admits a simple structure.
Assume that the state space $\mathcal{X}$ is equipped with a partial order $\preceq$
that captures progression (e.g., higher resource level or closer to completion).

For each state $x$, define the stop value
\begin{equation}
Q_s(x) := R(x),
\end{equation}
and the continuation value
\begin{equation}
Q_c(x) := \bar r(x) + \gamma \sum_{y\in\mathcal{X}} P_c(y\mid x)\,V(y),
\end{equation}
where $\bar r(x)$ is the expected one-step reward under $a_c$
and $V(\cdot)$ denotes the value function.
Define the stop advantage
\begin{equation}
D(x) := Q_s(x) - Q_c(x).
\end{equation}

\begin{assump}[Increasing stop advantage]\label{ass:increasing-stop-advantage}
If $x \preceq x'$, then $D(x) \le D(x')$.
\end{assump}

\vspace{0.5em}

\begin{theorem}[Upward-closed optimal stop region]
Under the above assumption, the optimal stop region
\begin{equation}
\mathcal{T}^* := \{x \in \mathcal{X} : D(x) \ge 0\}
\end{equation}
is upward-closed, i.e.,
\begin{equation}
x \in \mathcal{T}^*,\; x \preceq x'
\;\Rightarrow\;
x' \in \mathcal{T}^*.
\end{equation}
\end{theorem}

\begin{proof}[Proof sketch]
Let $x \in \mathcal{T}^*$ so that $D(x)\ge 0$.
If $x \preceq x'$, Assumption~\ref{ass:increasing-stop-advantage} implies $D(x') \ge D(x)\ge 0$.
Hence $x' \in \mathcal{T}^*$, proving upward-closedness.
\end{proof}

\begin{remark}[Interpretation]
Monotonicity of the stop advantage implies that if stopping is optimal at some level, it remains optimal for all higher levels. Thus, the stop set admits a threshold-like geometry rather than an arbitrary combinatorial structure.
\end{remark}

\section{Experimental Evaluation}

\subsection{Benchmark: Energy-Constrained Stochastic Navigation}

We evaluate the proposed certificate on a stochastic shortest-path (SSP) benchmark \cite{bertsekas1991analysis}
that captures a basic control tradeoff: pushing forward improves progress, but exposes the system to rare, high-impact energy spikes.
The physical interpretation is a mobile robot (UAV/UGV) traversing uncertain terrain under a finite battery budget, where occasional severe disturbances trigger costly recovery.

\begin{figure}[htb!]
\centering
\includegraphics[width=0.98\columnwidth, trim={0 128pt 0 95pt}, clip]{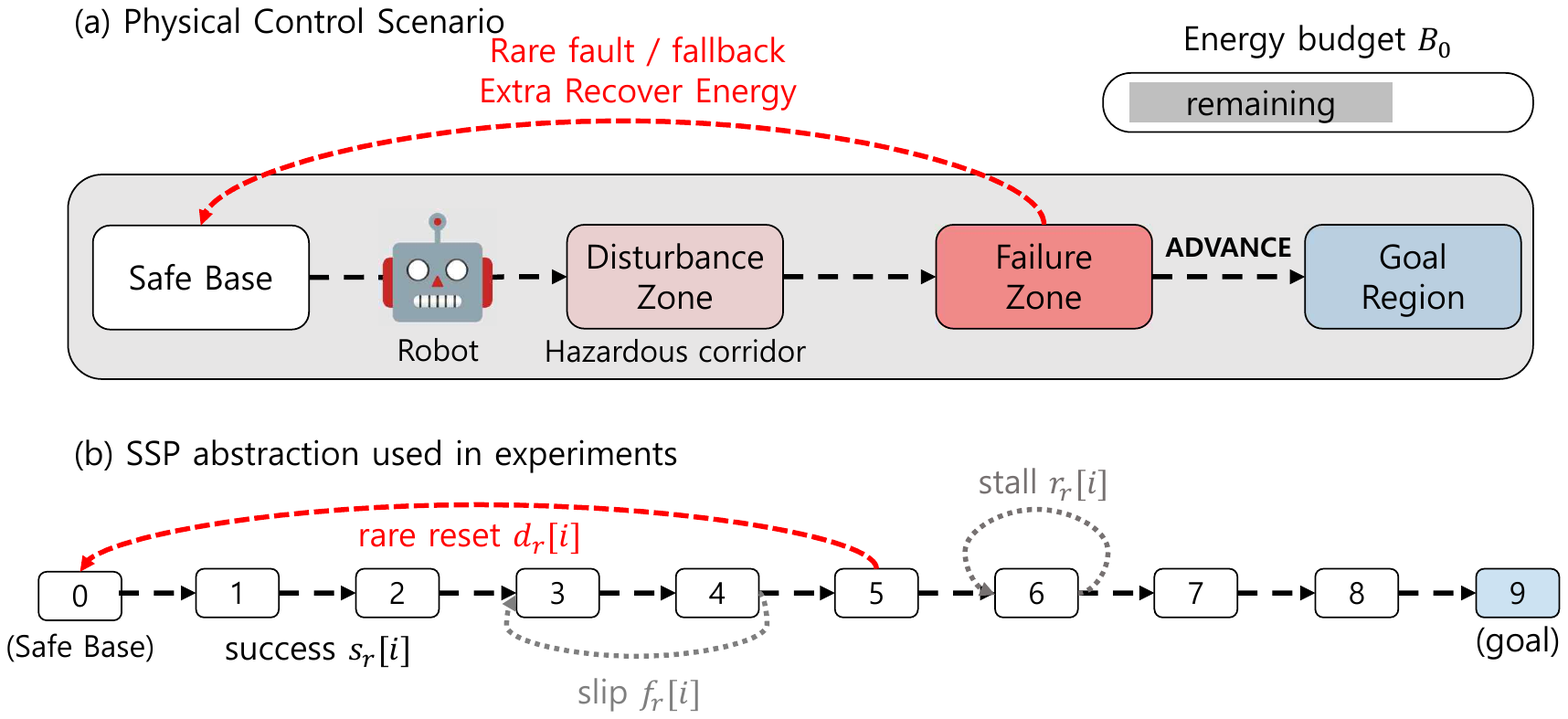}
\caption{Control-oriented SSP benchmark with rare disturbance-induced resets.}
\label{fig:ssp_schematic}
\end{figure}

\noindent
\textbf{State and actions.}
The state $i\in\{0,1,\dots,9\}$ represents a discretized progress index,
where $i=9$ is the absorbing goal and $i=0$ is the safe base.
At each step the controller chooses \textsf{ADVANCE} or \textsf{STOP}.

\noindent
\textbf{Reward model.}
The terminal reward is defined as
\begin{equation}
R(x_T) = 10\, x_T,
\end{equation}
so that reaching higher progress levels yields proportionally higher utility.
Stopping early preserves remaining budget but results in lower terminal reward.
Thus, the controller must trade off expected progress against the risk of budget violation.

\noindent
\textbf{Stochastic dynamics.}
Under \textsf{ADVANCE}, the next state is sampled from forward progress ($i\to i+1$),
slip ($i\to i-1$), stall ($i\to i$), and a rare reset ($i\to 0$).
Transition probabilities are level-dependent to reflect increasing difficulty with progress.

\noindent
\textbf{Energy cost with rare spikes.}
Each advance step incurs
$c_{\mathrm{base}}(i)=c_0+c_1 i$ with $c_0=1.0$, $c_1=0.6$.
If a reset to state $0$ occurs from $i>0$,
an additional recovery cost
$c_{\mathrm{rec}}(i)=\lambda_{\mathrm{reset}}(i+1)^2$
with $\lambda_{\mathrm{reset}}=0.25$ is added.
This produces a heavy-tailed cumulative energy profile driven by rare events.

\subsection{Policies and Evaluation Protocol}

We compare the following policies.

\noindent
\textbf{(Proposed) Cantelli policy.}
We restrict to threshold target sets $T(k)=\{i\ge k\}$.
Online, at state $i_t$ with remaining budget $\beta_t$,
the most aggressive feasible threshold satisfying
$\mu(i_t,k)+\kappa_\alpha\sigma(i_t,k)\le \beta_t$
is selected.

\noindent
\textbf{VaR/CVaR baselines.}
Sampling-based baselines estimate empirical VaR/CVaR \cite{rockafellar2000optimization}, \cite{NIPS2015_64223ccf}
of the cumulative cost distribution under each threshold policy
using Monte Carlo rollouts.

\noindent
\textbf{Naive baseline.}
The naive policy always advances until the goal is reached
or the deterministic budget is exhausted,
maximizing progress without risk control.

We evaluate at confidence levels $\alpha=0.95$
with budgets $B\in\{0,\dots,1000\}$.
For each $(\alpha,B)$ and policy,
$M_{\mathrm{eval}}=200$ independent rollouts are performed.

\subsection{Metrics}

\noindent
We report two metrics of performance.
First, safe mission utility,
\begin{equation}
J_{\mathrm{safe}}(B)
=
\mathbb{E}\!\left[ R(x_T)\,\mathbf{1}\{C\le B\}\right],
\end{equation}
which measures achieved progress only when the budget constraint is satisfied.
Second, the variance of cumulative energy, $\mathrm{Var}(C)$ across rollouts, which quantifies execution variability and predictability of resource usage.

\subsection{Results}

\begin{figure}[htb!]
\centering
\includegraphics[width=0.8\columnwidth]{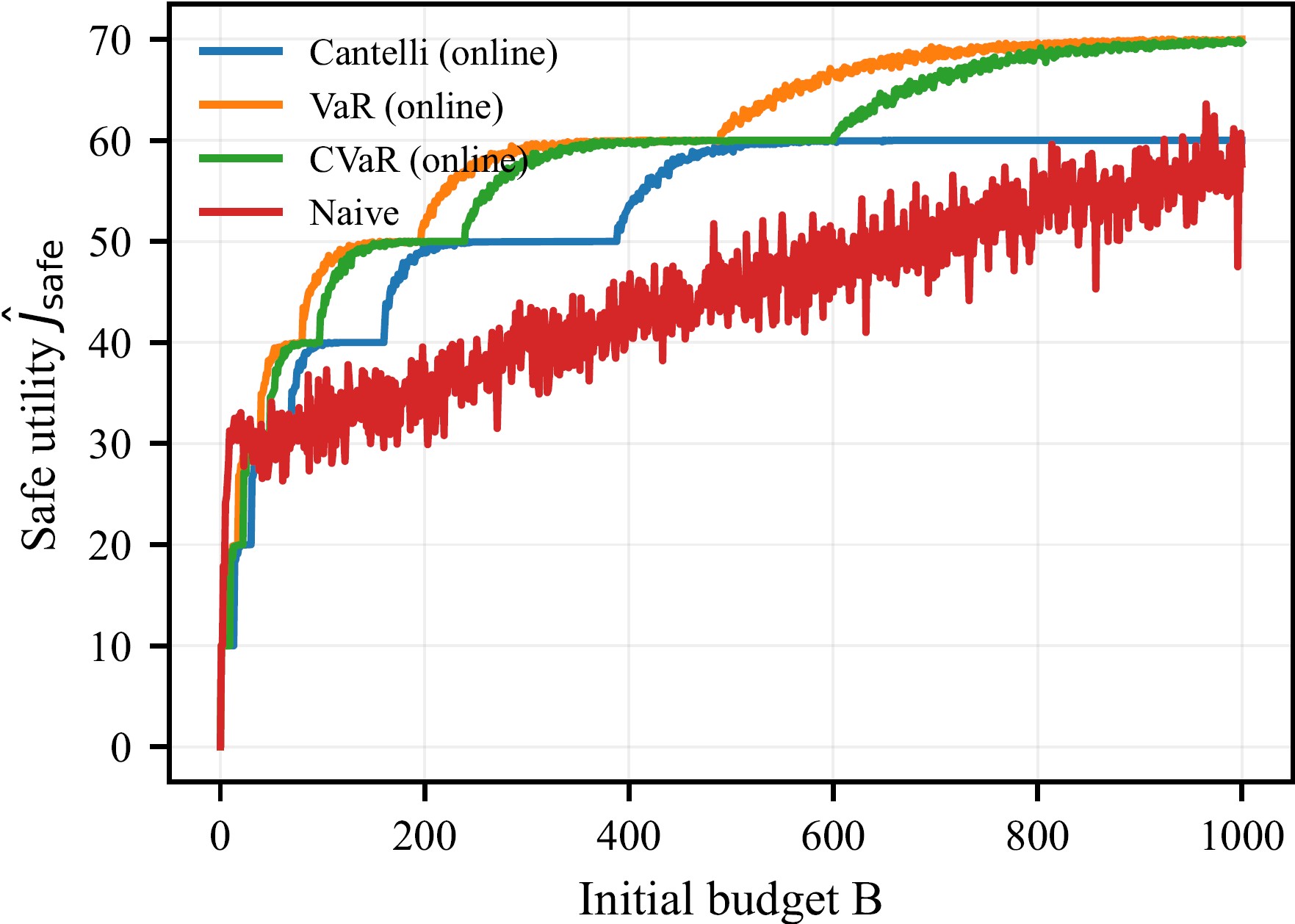}
\caption{Safe mission utility $J_{\mathrm{safe}}$ versus budget $B$.}
\label{fig:budget_jsafe}
\end{figure}

\begin{figure}[htb!]
\centering
\includegraphics[width=0.8\columnwidth]{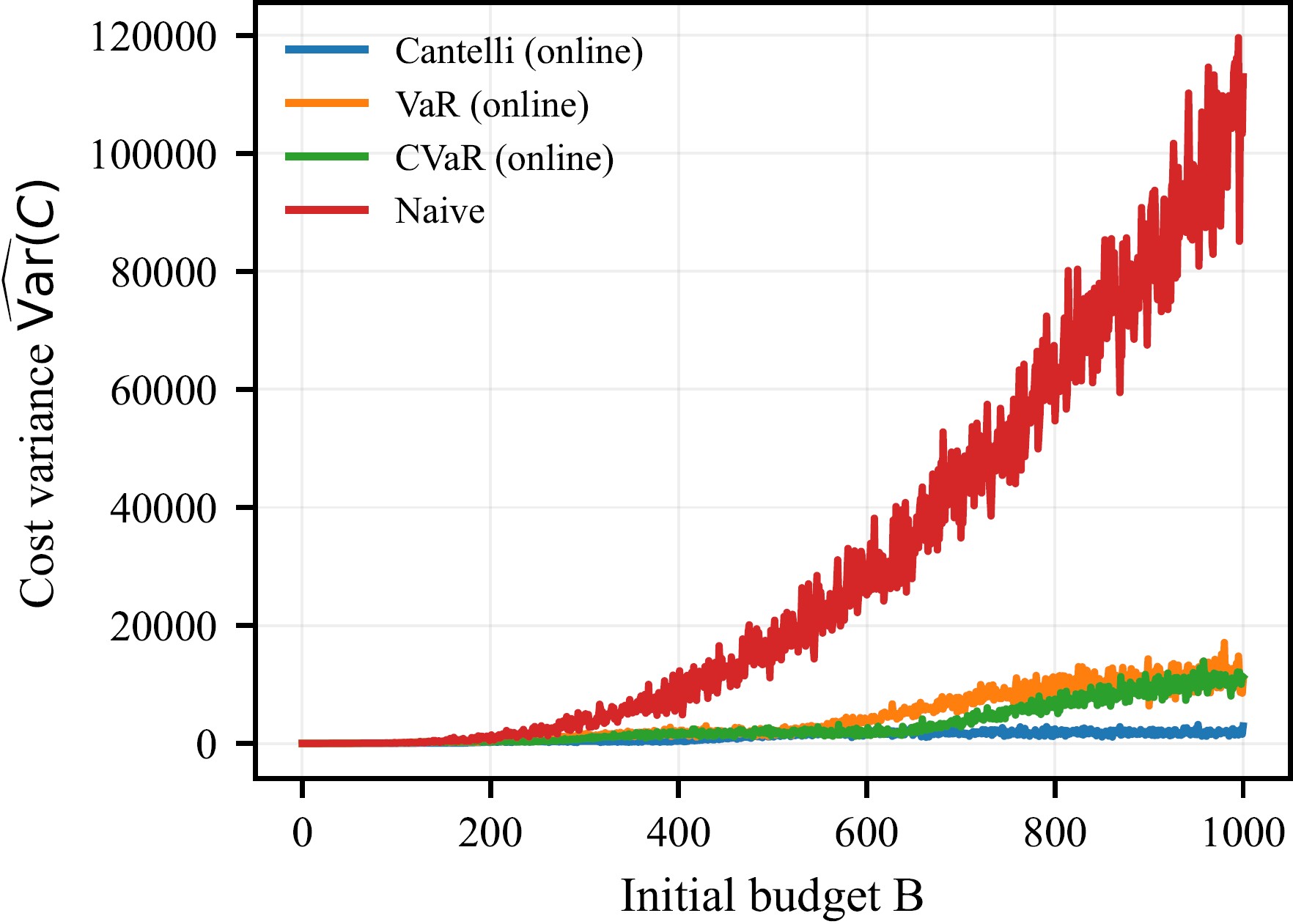}
\caption{Variance of cumulative energy $\mathrm{Var}(C)$ versus budget $B$.}
\label{fig:budget_varcost}
\end{figure}

Figures~\ref{fig:budget_jsafe} and \ref{fig:budget_varcost} illustrate the stability–performance tradeoff across budgets. While sampling-based VaR/CVaR policies achieve slightly higher safe utility by aggressively using estimated tail information, they exhibit significantly larger variance in cumulative energy due to rare reset events. Conversely, the Cantelli policy is moderately conservative but yields substantially lower cost dispersion. Overall, analytic, distribution-free certification slightly compromises reward but markedly improves resource predictability.

\section{Conclusion}

We propose a distribution-free framework for chance-constrained stopping in finite MDPs using exact hitting-cost moments and Cantelli's inequality. The resulting condition is tractable, time-consistent, and guarantees well-posedness and monotone stopping regions. Experiments show a competitive stability–performance tradeoff (safer utility with lower cost variability) compared to sampling-based VaR/CVaR baselines. Future work focuses on sharper bounds and learning-based extensions.

\section*{AI Declaration}

Generative AI tools were used for language editing. The authors take full responsibility for the content.
\section*{Acknowledgement}

First and foremost, I would like to express my deepest gratitude to Jesus, who guided me through a period of severe depression during my freshman year. What was once a dark and challenging time spent entirely on game MapleStory has, by His grace, been beautifully transformed into this very first research paper. I also extend my heartfelt thanks to my greatest teacher, Jungrye Park, for her invaluable guidance, and to Professor Soojean Han, whose steadfast support and belief in this project made this work possible.


\end{document}